\documentclass[11pt,a4paper]{article}

\usepackage[T1]{fontenc}
\usepackage[utf8]{inputenc}
\usepackage{newtxtext,newtxmath}
\usepackage[margin=1in]{geometry}
\usepackage{microtype}
\usepackage{graphicx}
\usepackage{booktabs}
\usepackage{tabularx}
\usepackage{array}
\usepackage{enumitem}
\usepackage[font=small,labelfont=bf,labelsep=period,skip=4pt]{caption}
\usepackage{cite}
\usepackage{xcolor}
\usepackage{float}
\usepackage{listings}
\usepackage[hidelinks]{hyperref}
\usepackage{xurl}
\usepackage{needspace}
\newcolumntype{L}{>{\raggedright\arraybackslash}X}
\setlist{nosep,leftmargin=1.2em}
\title{\bfseries The Value of the CT in the Scores: A Text-Only Baseline and a Multimodal LLM CT Reader on CT-SpatialVQA}
\author{Burak Kilicarslan\\[2pt]
  \normalsize Independent Researcher, İstanbul, Türkiye\\
  \normalsize\href{mailto:burak.kilicarslan.contact@gmail.com}{\texttt{burak.kilicarslan.contact@gmail.com}}\\
  \normalsize ORCID \href{https://orcid.org/0009-0005-7995-7650}{0009-0005-7995-7650}}
\date{}

\begin{document}
\maketitle

\begin{abstract}
CT-SpatialVQA~\cite{r1} showed that eight 3D medical vision--language models (VLMs) answer at most 44\% of 9,077 spatial questions about chest CT. We ask how much of such a score needs information from the CT itself, rather than general medical knowledge. We ran a general-purpose multimodal large language model (LLM), Claude Opus 5.5, in two ways: \textbf{Opus blind}, which sees only the question text, and the \textbf{Opus reader}, which opens each volume through a small viewer. On 2,270 questions from 405 volumes, one three-model jury judged both, together with the released VLM predictions, without knowing which system wrote an answer. Opus blind scores \textbf{60.9\%}; CT-CHAT, the best published VLM, scores 49.7\% under the same jury. The Opus reader scores \textbf{68.4\%}: access to the CT viewer raises jury-scored accuracy by \textbf{7.4 percentage points} (95\% CI 5.6--9.3) over Opus blind. The gain is largest for findings that are not in their usual location. Opus blind names the correct side for 33\% of left-sided findings and the Opus reader for 62\%, while right-sided findings do not improve; upper-lobe findings rise from 37\% to 56\%, and lower-lobe ones do not. In our re-run of CT-CHAT, adding the image raises its score by 2.7 points. A blind run of the same model separates the part of a score that comes from knowledge from the part that comes from the CT.
\end{abstract}

\section{Introduction}

CT-SpatialVQA~\cite{r1} is a benchmark of 9,077 report-derived spatial questions on 1,601 chest CT volumes from CT-RATE~\cite{r2}. It has six categories: laterality, vertical position, adjacency, central--peripheral position, anterior--posterior position and extent. Eight 3D medical VLMs average 34\% accuracy under a jury of large language models (LLMs). The best, CT-CHAT~\cite{r2}, reaches 43.7\%; as the paper's title puts it, current models are ``lost in volume''.

A spatial question about a CT can be answered in two ways: by reading the scan, or by knowing where such findings usually are. Report language is regular: atelectasis is usually basal, and many findings are on the right. Part of any score may therefore come from knowledge rather than from the CT. This is a known problem. In general VQA~\cite{r8,r9} and multimodal benchmarks~\cite{r14}, many questions can be answered without the image. Across general and medical image benchmarks, frontier models keep on average 70--80\% of their accuracy with no image at all, and medical benchmarks are the most affected~\cite{r15}. On two 3D brain MRI benchmarks, a text-only baseline matches some of the vision--language models~\cite{r16} or beats the best of them~\cite{r17}.

We ask two questions. How much of CT-SpatialVQA can a strong model answer from the question text alone? And how much does access to the CT, through a viewer, add on top? We run one general-purpose multimodal LLM in two ways: without the CT (\emph{Opus blind}), and with a simple viewer that lets it scroll, window and zoom as a radiologist would (the \emph{Opus reader}). Tool-using agents for 3D chest CT exist, built with task-specific tools or training~\cite{r18,r19,r20}; ours has no task-specific training. We use a general model on purpose: medical fine-tuning has not reliably improved models over their general base models~\cite{r21,r22}, and a prompted generalist beat specialist models on medical exam questions~\cite{r23}. This study is possible only because the authors of~\cite{r1} released their questions, model predictions and judging prompt.

\section{Methods}

\begin{figure}[t]
  \centering
  \includegraphics[width=\textwidth]{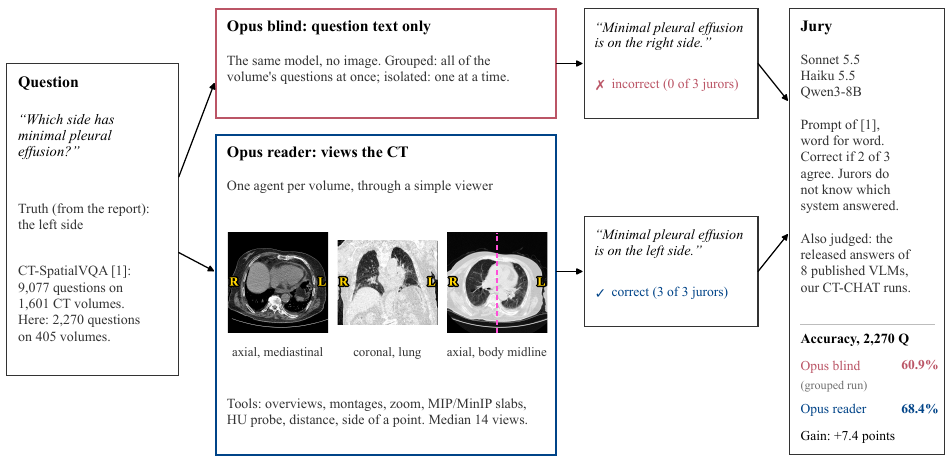}
  \caption{Study design, with one example question. Opus blind and the Opus reader are the same model, Claude Opus 5.5, and get the same question text; only the Opus reader can open the CT. The jury judges all systems' answers without knowing which system wrote them. The CT views of this volume are rendered with the viewer's code and simplified for print (radiological convention: patient right on the image left; dashed line: the body midline that the side check uses). CT images: CT-RATE~\cite{r2}, CC~BY-NC-SA~4.0.}
  \label{fig:design}
\end{figure}

Figure~\ref{fig:design} shows the design with one example question.

\paragraph{Data.} We use the CT-SpatialVQA questions and answers~\cite{r1} and the matching CT-RATE validation volumes~\cite{r2}. We split the 9,077 questions into eight patient-grouped shards of about 1,135 questions each, stratified by difficulty (the share of the eight published models that answered the patient's questions correctly) and by the share of side answers. We evaluated shards 1 and 2: 2,270 questions on 405 volumes from 329 patients. Ten volumes (2.5\%), from five CT-RATE studies, show only the head or neck but are paired with chest questions. We keep them in all totals; leaving them out changes no pooled score by more than 0.4 points. We compare with the released predictions of the eight published VLMs~\cite{r1}: CT-CHAT~\cite{r2}, Lingshu~\cite{r3} (listed as MedEvalKit in~\cite{r1}), MedGemma~\cite{r4}, RadFM~\cite{r5}, MERLIN~\cite{r6}, Med3DVLM~\cite{r7}, M3D~\cite{r10} and VILA-M3~\cite{r11}. These models saw one question at a time. We judge CT-CHAT's predictions on all 2,270 questions and the other seven on shard 1 (1,135 questions), and we also re-ran CT-CHAT ourselves (Section~\ref{sec:ctchat}).

\paragraph{How the Opus reader reads the CT.} One Opus agent reads each volume and answers all of its questions (median 6). It sees the volume under an opaque key, without the report. The viewer returns images in radiological convention (patient right on the image left), with orientation letters. The agent can request three-plane overviews, slice montages, single or zoomed slices, and maximum- or minimum-intensity projection (MIP/MinIP) slabs, in four windows. It can also read Hounsfield unit (HU) values, measure distances, and ask which side of the body midline a point is on (\texttt{side}). The prompt asks for overviews first, then targeted views for each question, a \texttt{side} check before naming a side, about 15 views in total, and one committed sentence per question (prompt in Appendix S5). We froze the prompt and viewer after a 10-volume pilot on shard 1, so shard 2 is a held-out test. A volume took a median of 14 views, 70,900 tokens and 2.4 minutes.

\paragraph{Opus blind.} The same model answers from the text alone, in the same one-sentence style. One question can reveal the answer to another. For example, one question mentions ``the nodule in the left upper lobe'' and the next asks ``which side is the nodule on?'' The grouped run therefore sees all of a volume's questions at once, exactly the text the Opus reader sees, and is our main comparison. The isolated run answers each question without the volume's other questions, as the published models did.

\paragraph{Jury.} Our jury replaces the original one, which used GPT-4o, Gemini 2.5 Flash and Qwen3~\cite{r1}, so that every system, including ours, is judged by the same jurors. We use the judging instructions of~\cite{r1} word for word, with three jurors: Claude Sonnet 5.5, Claude Haiku 5.5 and a locally run Qwen3-8B~\cite{r12}. An answer counts as correct when the mean vote is at least 0.66, the rule in the released code of~\cite{r1}; with three jurors that is 2 of 3. Items have opaque IDs, so no juror knows which system wrote an answer. On shard-1 baseline predictions our verdicts agree with the original jury's on 83.4\% of items (Cohen's $\kappa = 0.64$), and the model ranking is nearly the same (Spearman's $\rho = 0.90$). Our jury is 1.9--5.2 points more lenient: it scores CT-CHAT at 49.7\% on our questions, against 44.7\% under the original jury. Agreement is low for MERLIN, Med3DVLM and M3D (62--71\%, against 92--95\% for the other five), so we mark them \dag{} and draw no conclusion from them. Two jurors come from the Opus reader's model family; the third, Qwen3-8B, gives a similar gain from viewer access on its own. Qwen3-8B is also stricter than the two Claude jurors on CT-CHAT (41.7\% against 51.0--51.2\%) and more lenient on Opus blind (63.5\% against 60.1--60.4\%), so we see no sign that the Claude jurors favour Claude answers.

\paragraph{Statistics.} Figures show 95\% Wilson intervals. For pooled accuracies and paired gains we report patient-level bootstrap 95\% CIs (10,000 resamples). We test paired differences with McNemar's exact test. A second Opus reader run on 50 shard-1 volumes (280 questions) measures run-to-run variation. A separate model, Claude Fable 5.2, suggested from text alone a reason for each question on which the Opus reader and Opus blind (grouped) disagree (Appendix S3). Text features (answer words in the question, side and lobe cues) are defined in Appendix S1.

\section{Results}

\subsection{Text alone scores 61\%; access to the CT viewer adds 7 points}

\begin{figure}[t]
  \centering
  \includegraphics[width=\textwidth]{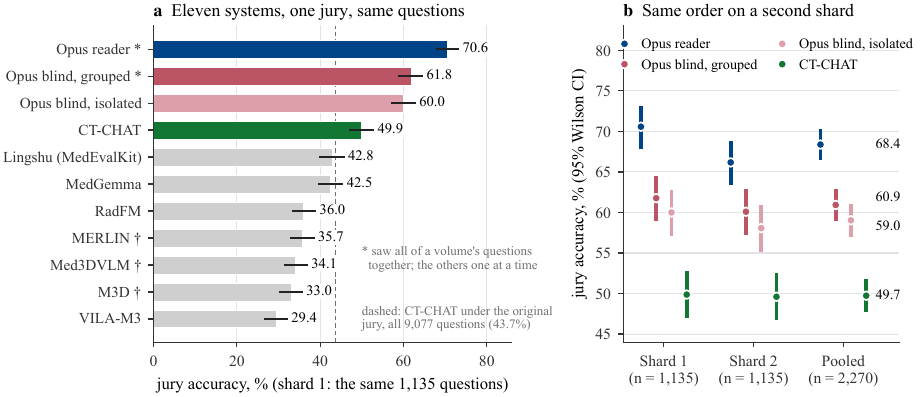}
  \caption{(a) All eleven systems on the same 1,135 shard-1 questions under one jury, with 95\% Wilson intervals. * Saw all of a volume's questions together; the others saw one question at a time. \dag{} Low agreement with the released verdicts. (b) The Opus reader, both Opus blind runs and CT-CHAT on each shard and pooled.}
  \label{fig:main}
\end{figure}

On shard 1, Opus blind scores 61.8\% (grouped) and 60.0\% (isolated), against 49.9\% for CT-CHAT and 29--43\% for the other published models, and the Opus reader scores 70.6\% (Fig.~\ref{fig:main}a). Shard 2 gives the same order (Fig.~\ref{fig:main}b). On all 9,077 questions, isolated Opus blind scores 60.0\%.

\begin{table}[t]
  \centering
  \caption{Pooled accuracy on 2,270 questions (\%), with patient-level bootstrap 95\% CIs.}
  \label{tab:pooled}
  \small
  \begin{tabularx}{\textwidth}{@{}p{3.3cm}*{4}{>{\centering\arraybackslash}X}@{}}
    \toprule
    & Opus reader & Opus blind, grouped & Opus blind, isolated & CT-CHAT \\
    \midrule
    Pooled & \textbf{68.4} (65.7--71.0) & \textbf{60.9} (57.9--64.0) & 59.0 (56.3--61.8) & 49.7 (46.9--52.6) \\
    Sonnet / Haiku / Qwen juror alone & 66.9 / 67.4 / 71.7 & 60.4 / 60.1 / 63.5 & 58.5 / 57.8 / 63.8 & 51.2 / 51.0 / 41.7 \\
    \bottomrule
  \end{tabularx}
\end{table}

\begin{table}[t]
  \centering
  \caption{Paired comparisons on the same 2,270 questions. Gains are computed from unrounded counts, so they can differ by 0.1 from differences of the rounded accuracies in Table~\ref{tab:pooled}.}
  \label{tab:paired}
  \small
  \begin{tabularx}{\textwidth}{@{}Llll@{}}
    \toprule
    Comparison & Gain, points (95\% CI) & Questions won vs lost & Exact $p$ \\
    \midrule
    Opus reader $-$ Opus blind, grouped (access to the CT viewer) & \textbf{+7.4} (5.6 to 9.3) & 306 vs 137 & $6\times10^{-16}$ \\
    Opus reader $-$ Opus blind, isolated & +9.3 (7.3 to 11.4) & 365 vs 153 & $5\times10^{-21}$ \\
    Opus blind, grouped $-$ isolated (other questions) & +1.9 (0.1 to 3.7) & 200 vs 157 & 0.03 \\
    Opus blind, grouped $-$ CT-CHAT & +11.2 (9.0 to 13.4) & 439 vs 185 & $9\times10^{-25}$ \\
    Opus reader $-$ CT-CHAT & +18.6 (16.3 to 20.9) & 569 vs 146 & $9\times10^{-60}$ \\
    \bottomrule
  \end{tabularx}
\end{table}

Tables~\ref{tab:pooled} and~\ref{tab:paired} give the pooled accuracies and the paired comparisons. The gain from viewer access holds on both shards (+8.8 and +6.1 points) and under each juror alone (+6.5 Sonnet, +7.3 Haiku, +8.3 Qwen). It comes from open-ended questions (+10.4 points); on yes/no questions the two runs score about the same (91.6\% against 92.6\%, $p = 0.44$). It appears in all six spatial categories (+7.5 to +10.4, all significant after Bonferroni correction for six tests; Appendix S4). Seeing the volume's other questions is worth 1.9 points to Opus blind, almost all of it on the 244 side questions whose side another question names (+12.7 points, against +0.6 elsewhere). A repeat Opus reader run on 280 questions scored 63.6\%, against 65.0\% for the first ($\kappa = 0.69$); both beat Opus blind on the same questions (56.8\%) by 7--8 points.

\subsection{Where the text-only answers come from}\label{sec:sources}

\begin{figure}[t]
  \centering
  \includegraphics{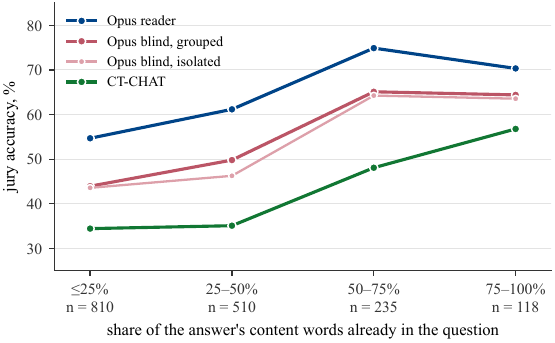}
  \caption{Open-ended questions: accuracy against the share of the ground-truth answer's content words already in the question (13 answers without content words left out).}
  \label{fig:leakage}
\end{figure}

Yes/no questions are a quarter of the set (584 of 2,270). Opus blind (grouped) gets 92.6\% of them right. On open-ended questions it is right on 842 of 1,686. In 381 of these (45\%), at least half of the answer's content words are already in the question. In 93 (11\%), another question on the same volume contains them. The other 368 (44\%) come from medical knowledge and report habits, often stock phrases such as ``in both lungs'' (17) or ``at the lower end of the esophagus'' (15) (Table~\ref{tab:examples}). Accuracy rises with the share of answer words in the question, from 44\% to 64\% (Fig.~\ref{fig:leakage}). The ten head and neck volumes show this directly: their 58 chest questions cannot be answered from the image, yet Opus blind (grouped) gets 71\% of them right and the Opus reader 69\%. Without a usable image, the reader seems to fall back on the same text knowledge. The prompt asks for a committed answer, and only 2 of the 10 reader agents reported that the scan was not a chest CT.

\begin{table}[t]
  \centering
  \caption{Open-ended questions Opus blind (grouped) answered correctly without the CT.}
  \label{tab:examples}
  \small
  \begin{tabularx}{\textwidth}{@{}LLLL@{}}
    \toprule
    Question & Ground truth & Opus blind answer & Where the answer comes from \\
    \midrule
    Where is the sliding type hiatal hernia located? & At the lower end & Esophageal hiatus, distal esophagus & Anatomy: it is always there \\
    Where are the millimetric stones located? & In the gallbladder & In the gallbladder lumen & Stones on a chest CT are gallstones \\
    In which organ and scan region is a diffuse hypodense appearance noted? & Liver, upper abdomen sections & Liver (hepatic steatosis), upper abdominal sections & Common incidental finding \\
    Where are compressive atelectasis and pleuroparenchymal density increases observed? & Lower lobes of both lungs & Both lower lobes, next to the effusions & Effusions collect at the lung bases \\
    What is the spatial orientation of the crazy paving appearances? & Peripheral-subpleural & Bilateral, peripheral subpleural & Another question on the same volume \\
    \bottomrule
  \end{tabularx}
\end{table}

\subsection{Viewer access helps most for findings in unusual locations}

\begin{figure}[t]
  \centering
  \includegraphics[width=\textwidth]{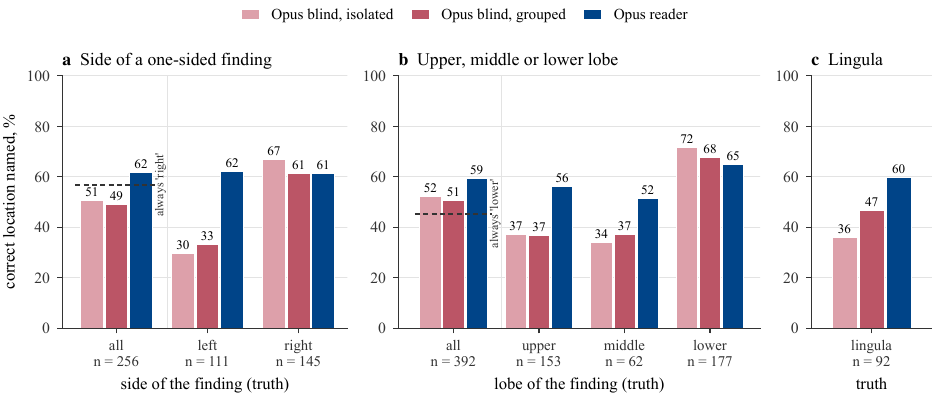}
  \caption{Share of answers that name the correct location, for findings whose location no question on the volume names (Appendix S1). (a) Side of a one-sided finding. (b) Lobe (upper, middle or lower) of a lung finding. (c) Lingula. Dashed lines: always answering ``right'' or ``lower''.}
  \label{fig:priors}
\end{figure}

Without the CT, the model names the usual location (Fig.~\ref{fig:priors}; the numbers below are for the grouped run). \textbf{Side:} of 256 one-sided findings, 57\% are on the right. Opus blind names the correct side for 33\% of left-sided findings and the Opus reader for 62\%; for right-sided findings both reach 61\%. Judged on the full answer, jury accuracy on these 256 questions rises from 34.8\% to 53.1\% ($p = 2\times10^{-7}$). \textbf{Lobe:} of 392 lung findings, the share with the correct lobe (upper, middle or lower) rises from 37\% to 56\% for upper-lobe findings and from 37\% to 52\% for middle-lobe ones. Lower-lobe findings do not improve (68\%, against 65\%). \textbf{Lingula:} Opus blind names the lingula for 47\% of 92 lingula findings, the Opus reader for 60\%. A default answer is right only as often as the usual location is the true one. Viewer access helps in the other cases. A text-only audit points the same way (Appendix S3): side or lobe is the suggested reason for 174 of the 306 questions that viewer access won, and 70 of the 443 disagreements look like jury noise or a doubtful label. Counting these 70 as ties, the gain is 6.7 points instead of 7.4.

\subsection{CT-CHAT with and without the image}\label{sec:ctchat}

\begin{figure}[t]
  \centering
  \includegraphics[width=\textwidth]{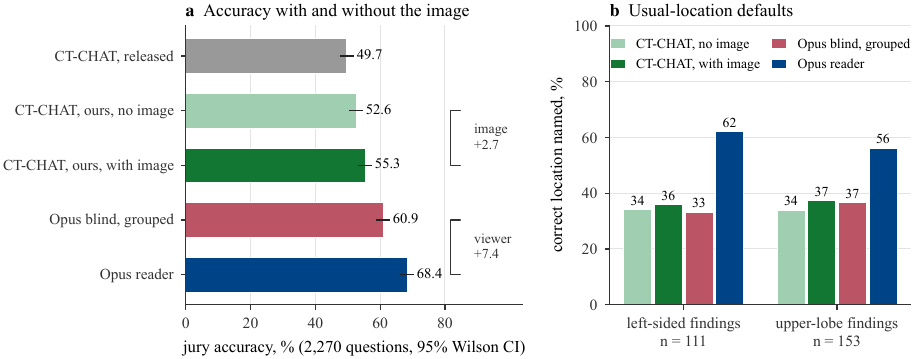}
  \caption{(a) CT-CHAT as released and in our runs without and with the image, against Opus blind (grouped) and the Opus reader. (b) Correct location named for left-sided and upper-lobe findings (the sets of Fig.~\ref{fig:priors}).}
  \label{fig:ctchat}
\end{figure}

We re-ran CT-CHAT (Llama 3.1 8B version) on our 2,270 questions (Fig.~\ref{fig:ctchat}). We ran it once with the question only, and once with CT-CHAT's \texttt{<image>} placeholder before the question, as its own chat interface does (setup in Appendix S2). The question-only run scores 52.6\% and the released predictions 49.7\% (same verdict on 82\% of questions). The released answers are much longer (median 103 words against 12), so the generation settings differ, and we make no claim about how the released predictions were produced. With the image, CT-CHAT scores 55.3\%: a gain of 2.7 points (95\% CI 1.1--4.4), against 7.4 for the Opus reader, and still below Opus blind. It does not correct the usual-location defaults. Left-sided findings go from 34\% to 36\% (Opus reader 62\%), and upper-lobe findings from 34\% to 37\% (Opus reader 56\%).

\section{Discussion}

\paragraph{What a score measures.} A strong language model can answer about 60\% of CT-SpatialVQA without the CT, mostly from the question's own words and from where findings usually lie. Without the image, it already outscores every published 3D VLM, so part of the gap between such a model and the VLMs is language knowledge rather than vision. The part of the score that needs the CT is smaller: 7.4 points for this model and viewer, largest for findings that are not in their usual location. For any 3D medical VQA benchmark, a blind run of the same model is a simple check, and the paired difference from the run with the CT measures image use without mixing in language ability. Related work removes the questions any model answers without the image~\cite{r15}, or rebalances answers until text-only scores fall~\cite{r17}.

\needspace{6\baselineskip}
\paragraph{Limitations.}
\begin{itemize}
  \item \textbf{Coverage and repeats.} We evaluated two of eight shards, and each condition ran once. Two Opus reader runs differ by 1.4--3.4 points, and the bootstrap covers patient sampling only.
  \item \textbf{Viewer help.} The viewer marks the patient's left and right and offers a side check, and the prompt asks for that check before naming a side. We did not run the reader without them, so part of the gain on side questions may come from this help rather than from reading the image alone.
  \item \textbf{Grouped questions.} The Opus reader saw all of a volume's questions, while the published models saw one at a time. On 176 questions from 30 volumes, a reader that saw each question alone scored 66.5\%, against 69.9\% and 66.5\% for two runs that saw them all (difference from their mean $-1.7$ points, 95\% CI $-9.9$ to 5.9), which is within run-to-run noise.
  \item \textbf{Prompts and answer style.} The published VLMs were run with the benchmark's prompts (question only for CT-CHAT and RadFM; a generic instruction for MedGemma and Lingshu), while our prompts ask for one committed, report-style sentence, which may suit the jury better. Both Opus runs share this style, so it does not affect the 7.4-point gain from viewer access; our shorter-answer CT-CHAT re-run without the image (52.6\% against 49.7\% released) suggests that answer length explains only a small part of the gap to Opus blind.
  \item \textbf{Ground truth and jury.} Ground truth comes from reports, and the jury is three language models; no radiologist checked a verdict.
  \item \textbf{Models.} We tested one model, which may have seen CT-RATE-style reports in training. Any such knowledge is already included in the Opus blind scores, but we did not run smaller blind models. Our CT-CHAT runs use the 8B version; we could not confirm the version or settings used in~\cite{r1}.
\end{itemize}

\section{Conclusion}

Without the CT, a general-purpose multimodal LLM answers 61\% of CT-SpatialVQA questions; with it, 68\%. The 7.4-point gain from access to the CT viewer is largest for findings on the left side, in the upper and middle lobes, and in the lingula. In our re-run, the best published model gains under 3 points from the image. Running the same model blind shows which part of a score comes from the CT.

\section*{Data, code and use of AI tools}

\paragraph{Data.} CT-RATE~\cite{r2} (CC BY-NC-SA 4.0) was used for non-commercial research only. The Opus reader received rendered views under opaque keys, without reports or patient metadata, through Anthropic's hosted Claude service; Opus blind and the jury received text only. No CT data are redistributed.

\paragraph{Code.} Code will be released upon publication; until then it is available from the author on reasonable request.

\paragraph{Use of AI tools.} Claude (Anthropic) was used to help build the analysis code and polish the manuscript.

\section*{Appendix}

\subsection*{S1. Definitions and batching}
\begin{itemize}
  \item \emph{Answer words in the question:} the share of the answer's content words (letters only, longer than two characters, minus a short stop list) that also appear in the question.
  \item \emph{Source of a correct blind answer (Section~\ref{sec:sources}):} ``in the question'' if that share is at least 0.5; otherwise ``another question'' if at least half of the content words appear in the volume's other questions; otherwise ``knowledge''.
  \item \emph{Side cue:} a question names a side if it contains ``left'', ``right'', ``bilateral'' or ``both''. Fig.~\ref{fig:priors}a keeps one-sided findings whose own question names no side and whose true side appears in no other question on the volume.
  \item \emph{Lobe cue:} the words upper, middle and lower. Fig.~\ref{fig:priors}b keeps answers that name a lobe, lingula or segment with exactly one of these words, which neither the finding's own question nor any other question on the volume contains.
  \item \emph{Non-chest screen:} the share of in-body voxels between $-950$ and $-650$~HU is at most 0.073 in the ten head and neck volumes and at least 0.10 in every chest volume.
  \item \emph{Isolated Opus blind batching:} 150 questions per call, shuffled across patients, with the instruction to answer each independently. About 8\% of questions shared a call with another question from the same volume.
\end{itemize}

\subsection*{S2. CT-CHAT setup}
We used the CT-CHAT Llama 3.1 8B adapter, the CT-CLIP encoder from CT-RATE~\cite{r2}, base Llama 3.1 8B Instruct weights and the benchmark's inference code~\cite{r1}: chat template ``llama3'', greedy decoding, at most 128 new tokens, fp16. The released loader stops with an embedding-size mismatch, so we added one resize and changed nothing else. Volumes were encoded at the CT-CHAT preprocessing ($0.75\times0.75\times1.5$~mm, HU clipped to $\pm1000$, $480\times480\times240$). The with-image run puts before the question the same prefix that CT-CHAT's own interface sends, verbatim: \verb|<image>\n <provided>|.

\subsection*{S3. Suggested reasons for gains and losses}
\begin{figure}[ht]
  \centering
  \includegraphics[width=\textwidth]{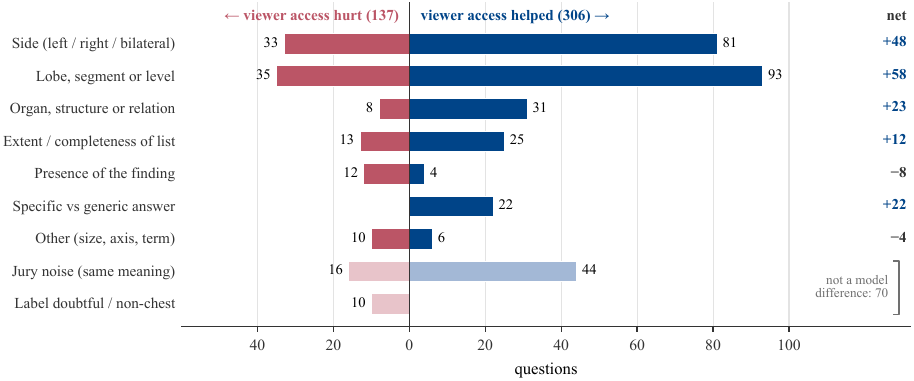}
  \caption{Suggested reasons for the 443 questions on which the Opus reader and Opus blind (grouped) disagree, one label per question (Claude Fable 5.2, text only). Blue: the Opus reader was right; red: Opus blind was right. Pale rows are not a model difference.}
  \label{fig:reasons}
\end{figure}

A correct answer can rest on a wrong reading of the image~\cite{r24}. A separate model, Claude Fable 5.2 (the auditor), therefore suggested a reason from a fixed list for each of the 443 questions on which the Opus reader and Opus blind (grouped) disagree. The auditor saw text only and comes from the same vendor as the Opus reader. In its labels (Fig.~\ref{fig:reasons}), side and lobe account for 174 of the 306 gains and 68 of the 137 losses. That is 106 of the net gain of 169 questions. In 253 of all 306 gains (83\%), the Opus blind answer looks like a default. It says ``right'' for a left-sided finding, ``lower lobe'' for the middle lobe, lingula or an upper lobe, and the sternum for sutures that are in fact on the stomach. About half of the losses are labelled as a wrong location. Of the 137, 35 name the wrong lobe, segment or level and 33 the wrong side (13 of these reduce a bilateral finding to one side). Only 6 are labelled as a missed finding and 6 as a finding that is not there. The labels come from text alone, so they are suggested explanations, not errors verified on the image. About one discordant verdict in six (70 of 443) is jury noise or a doubtful label. Counting these as ties, the gain is 6.7 points instead of 7.4.

\needspace{14\baselineskip}
\subsection*{S4. Results by question category}

\begin{table}[H]
  \centering
  \caption{Pooled jury accuracy (\%) by question category, 2,270 questions. A question can belong to several spatial categories. Gain: Opus reader $-$ Opus blind (grouped), in points, from unrounded counts; exact McNemar $p$. All six spatial categories stay significant after Bonferroni correction for six tests.}
  \label{tab:categories}
  \small
  \begin{tabular}{@{}lrrrrrrl@{}}
    \toprule
    Category & $n$ & Opus reader & \multicolumn{2}{c}{Opus blind} & CT-CHAT & Gain & Exact $p$ \\
    \cmidrule(lr){4-5}
    & & & grouped & isolated & & & \\
    \midrule
    Laterality & 1,623 & 64.9 & 57.1 & 53.9 & 45.0 & +7.8 & $4\times10^{-12}$ \\
    Vertical position & 1,133 & 59.7 & 50.2 & 47.9 & 39.0 & +9.4 & $6\times10^{-11}$ \\
    Adjacency & 1,082 & 65.4 & 55.0 & 54.0 & 44.3 & +10.4 & $2\times10^{-13}$ \\
    Central--peripheral & 553 & 68.0 & 60.4 & 60.0 & 54.8 & +7.6 & $9\times10^{-6}$ \\
    Anterior--posterior & 434 & 60.6 & 50.7 & 51.2 & 41.7 & +9.9 & $6\times10^{-6}$ \\
    Extent & 322 & 69.6 & 62.1 & 57.5 & 43.2 & +7.5 & 0.004 \\
    \midrule
    Open-ended & 1,686 & 60.3 & 49.9 & 48.5 & 38.0 & +10.4 & $1\times10^{-18}$ \\
    Yes/no & 584 & 91.6 & 92.6 & 89.6 & 83.7 & $-1.0$ & 0.44 \\
    \bottomrule
  \end{tabular}
\end{table}

\subsection*{S5. Reader prompt}
The frozen prompt given to each Opus reader agent, verbatim except that local paths are replaced by \texttt{<project>} and the Python interpreter path by \texttt{python}. \texttt{\{K\}} is the opaque volume key and \texttt{\{ARM\}} the run name. The commands it lists are the viewer's full tool set.

\begin{lstlisting}
You are a radiologist reading one chest CT scan through a viewer, to answer questions about it.

Volume key: {K}. Questions: <project>/runs/{ARM}/in/{K}.json (a list of {"id", "question"}). All questions are about this one scan.

VIEWER: run with the Bash tool, then open the printed PNG path with the Read tool:
  python <project>/tools/viewer.py {K} <command> --outdir <project>/runs/{ARM}/views
Commands:
  info                                    shape, spacing, extent (text)
  overview --window W                     3 axial + 3 coronal + 3 sagittal slices in one image
  montage --plane P --from N1 --to N2 --n 8..16 --window W [--slab MM --mode mip|minip]    scroll a range in one image
  slice --plane P --index N --window W [--center A B --fov MM] [--slab MM --mode mip|minip|mean]
        one slice; --center A B with --fov zooms in (A = bottom-tick index, B = right-tick index of that view)
  probe X Y Z                             HU at a voxel and 5 mm ball mean (text)
  measure X1 Y1 Z1 X2 Y2 Z2               distance in mm (text)
  side X Y Z                              patient side of a point, measured from the body midline (text)
Planes: axial (index z), coronal (index y), sagittal (index x). Windows: lung, mediastinum, bone, abdomen.
Index axes: x grows toward the patient's RIGHT, y toward ANTERIOR, z toward SUPERIOR. Every view is radiological and carries orientation letters (patient right is on the viewer's LEFT) and index ticks; trust the letters for left / right. Zoomed views and sagittal slices also print the patient side of the view centre.

WORKFLOW: info, overview (mediastinum), overview (lung), then targeted views for the questions (montages to scroll through a region, zoomed slices, lung MIP slabs for nodules, bone window for bones). Budget: about 15 views in total. Decide each answer from what you see; when the image is inconclusive, give the most likely answer.
LEFT / RIGHT CHECK: before you write any answer that names a side, run `side X Y Z` on the finding (or read the side line printed under a zoomed or sagittal view). Never infer the side from index numbers alone.

ANSWER STYLE
- One short sentence per question (at most ~20 words), worded like a finding in a radiology report.
- Commit to ONE answer: say yes/no when asked, and name the side (right / left / bilateral), lobe or segment, structure, level or extent the question asks for.
- Do not hedge, do not list alternatives, do not explain, do not say "cannot be determined"; if unsure, give your single best answer.

RULES: use only the Bash tool for the viewer command above, and the Read tool for the question file and the PNGs the viewer prints. Do not open any other file or directory, do not run any other code, do not search the web.

Write <project>/runs/{ARM}/out/{K}.jsonl with one JSON object per line, {"id": "...", "answer": "..."}, covering every question.

Reply with only: done <number of answers> views=<number of views you opened>
\end{lstlisting}

\end{document}